\pdfoutput=1
\documentclass[10pt,twocolumn,letterpaper]{article}
\usepackage[T1]{fontenc}
\usepackage{mathptmx}
\usepackage[margin=0.75in,columnsep=0.3in,top=0.85in,bottom=0.9in]{geometry}
\usepackage{graphicx}
\usepackage[font=small,labelfont=bf,textfont=normal]{caption}
\usepackage{titlesec}
\usepackage{fancyhdr}
\usepackage{microtype}
\usepackage{enumitem}
\usepackage[hidelinks]{hyperref}
\usepackage{url}

\titleformat{\section}{\large\bfseries}{\thesection}{0.6em}{}
\titlespacing*{\section}{0pt}{10pt}{4pt}
\titleformat{\subsection}{\normalsize\bfseries}{\thesubsection}{0.6em}{}
\titlespacing*{\subsection}{0pt}{8pt}{3pt}

\title{\vspace{-0.4in}\textbf{\LARGE Open-Ear Active Noise Cancellation on\\Wireless Smart Glasses}}
\author{Vishal Choudhari$^{*}$, Malek Itani$^{*}$, Elliot Metcalf, Irtaza Shahid,\\
Jason Beissel and Shyamnath Gollakota\\[2pt]
{\small $^{*}$Co-primary authors, listed alphabetically}\\
Hearvana AI}
\date{}

\begin{document}
\maketitle
\thispagestyle{fancy}

\noindent\textbf{\large Abstract}\par\smallskip
\noindent We present the first wireless active noise cancellation (ANC) system for open-ear smart glasses. Our glasses cancel environmental noise at the wearer's ears while keeping the ear canal open, and run entirely on the glasses without any wired connection to external hardware. We evaluate our system live on five people in five different rooms, with noise playing in the room while the glasses play speech or music. With ANC on, the word error rate of a speech recognizer on audio played by the glasses fell from 48\% to 16\%, and predicted speech intelligibility and music quality improved in all 15 runs. In a listening study with 20 participants, listeners identified 72\% of words with ANC on compared to 55\% with ANC off, and all 20 participants preferred ANC on.

\section{Introduction}
Smart glasses are quickly becoming an everyday wearable, and audio is one of their primary interfaces~\cite{rayban,androidxr}. Wearers stream music, take calls and talk to voice assistants through speakers built into the temples. Unlike earbuds, these speakers sit outside the ear and leave the ear canal open. As a result, wearers stay aware of their surroundings and can wear the glasses comfortably throughout the day.

However, this openness also lets the world in. In a busy office, a caf\'e or on a train, environmental noise competes directly with the audio the glasses play, and nothing blocks it. Today, a wearer has two options: increase the volume, which makes the audio louder but does not remove the noise, or switch to earbuds, which defeats the purpose of having audio on the glasses.

Headphones and earbuds address this problem using active noise cancellation (ANC). First proposed in 1936~\cite{lueg}, ANC plays an anti-noise signal that destructively interferes with the noise at the ear~\cite{kuo,elliott}. ANC is now standard in headphones, earbuds and aviation headsets. However, existing ANC systems are designed for devices that sit in or over the ear. Concurrent work on noise cancellation for open-ear glasses wires the glasses to external computing hardware~\cite{yuan2026}, which makes it impractical for everyday use.

In this paper, we ask the following question: \emph{can wireless smart glasses cancel the noise at your ear?} A positive answer would turn smart glasses from devices that play sound into devices that shape what wearers hear from their real-world acoustic scene.

\begin{figure}[t]
\centering
\includegraphics[width=0.65\columnwidth]{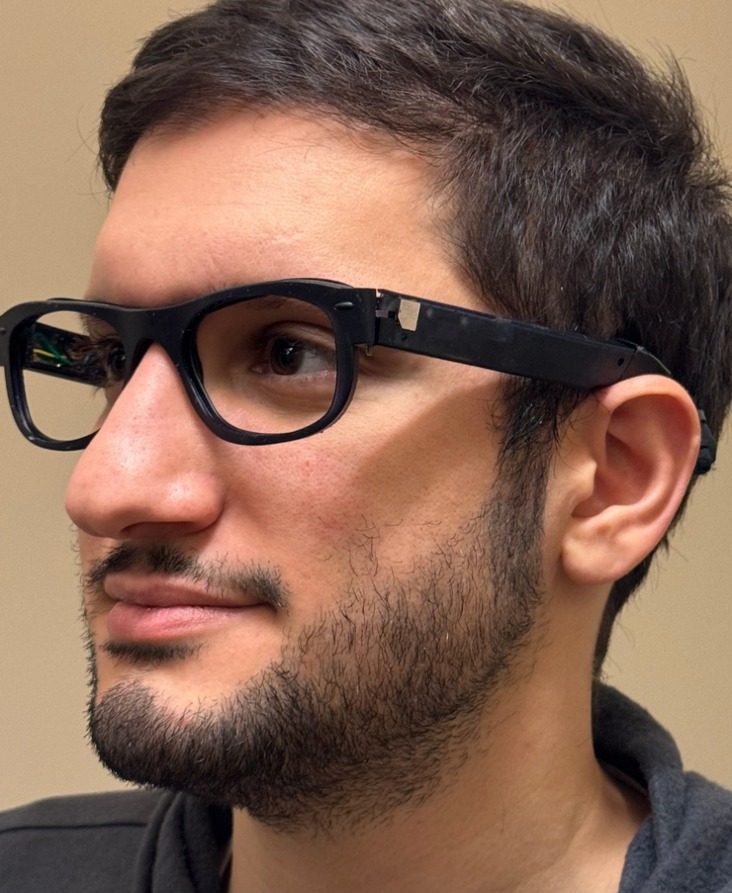}
\caption{Our wireless noise-cancelling smart glasses.}
\label{fig:glasses}
\end{figure}

We present the first wireless ANC system for open-ear smart glasses. We build custom smart glasses with open-ear speakers and frame microphones (Fig.~\ref{fig:glasses}), and run noise cancellation in real time on the glasses, without any tether to a computer. Our system uses an on-device deep learning algorithm and requires only a one-time calibration per wearer. Since the goal of ANC on smart glasses is to make the audio they play easier to hear, we evaluate our system on what reaches the wearer's ear when the glasses play speech and music in a noisy room. We measure speech intelligibility, speech recognition accuracy and music quality, and conduct a listening study with 20 participants.

\textbf{Results.} We evaluate our glasses live on five people, each in a different room, with three types of noise. Our results are as follows:
\begin{itemize}[leftmargin=*,itemsep=1pt,topsep=2pt]
\item With ANC on, an automatic speech recognizer made 16.2\% word errors on speech played by the glasses, compared to 47.8\% with ANC off. Predicted speech intelligibility (ESTOI) increased from 0.25 to 0.43 and improved in all 15 runs.
\item Music quality, measured using HAAQI, improved in all 15 runs.
\item In a listening study, participants identified 72\% of words with ANC on, compared to 55\% with ANC off. All 20 participants rated ANC on higher than ANC off.
\end{itemize}

\textbf{Contributions.} We make the following contributions:
\begin{itemize}[leftmargin=*,itemsep=1pt,topsep=2pt]
\item We present the first wireless active noise cancellation system for open-ear smart glasses, which runs in real time on the glasses and on battery power.
\item We show that ANC on smart glasses improves the intelligibility of speech, the accuracy of speech recognition and the quality of music played by the glasses in noisy rooms.
\item We conduct a listening study with 20 participants, which shows that people identify more words with ANC on, and that all participants prefer ANC on.
\end{itemize}

\section{Related Work}
\textbf{Active noise cancellation.} ANC dates back to Lueg's 1936 patent~\cite{lueg} and is now standard in headphones, earbuds and aviation headsets~\cite{kuo,nelson}. These systems sit in or over the ear canal. Our work brings ANC to open-ear smart glasses, where the speakers sit on the frame and the ear canal stays open.

\textbf{Virtual sensing.} Virtual sensing estimates the sound at a location where no microphone can be placed, using remote sensors~\cite{roure,moreau}. It has been used in active headrests~\cite{rafaely}, vehicle cabins~\cite{jung} and distributed networks~\cite{xiao2020}. These systems require the head to stay near fixed infrastructure, often with head tracking. MUTE~\cite{mute} instead uses IoT relays that forward sound wirelessly ahead of its arrival at an ear device. Our glasses do not rely on any infrastructure in the environment.

\textbf{Learning-based and spatially selective ANC.} Deep learning has been used to generate anti-noise~\cite{deepanc} and to select control filters~\cite{shi2020}. Spatially selective ANC suppresses noise from some directions while preserving others~\cite{xiao2023}, including on open-fitting hearables~\cite{xiao2024}. These methods assume a microphone near the ear, and the open-fitting work is evaluated in simulation. In contrast, we evaluate a wearable system live on people.

\textbf{Noise cancellation on open-ear glasses.} The closest work is concurrent work~\cite{yuan2026}, which demonstrates noise cancellation on open-ear glasses. That system runs on a Raspberry Pi and a DSP board wired to the glasses. In contrast, our system is wireless and runs on the glasses, and we measure its benefits live on people.

\textbf{Hearable systems.} Prior work on hearables has focused on speech enhancement~\cite{clearbuds}, sound bubbles~\cite{bubbles}, semantic hearing~\cite{semantic}, target speech hearing~\cite{lookonce} and programmable speech AI accelerators~\cite{itani2025}. These systems use earbuds or headphones that sit in or over the ear. Our work brings active cancellation to wireless open-ear smart glasses.

\section{Wireless Hardware Prototype}
Our prototype smart glasses (Fig.~\ref{fig:glasses}) look and are worn like regular glasses. Each temple has an open-ear speaker that sits near, but not inside, the ear, and microphones are embedded in the frame. The glasses are powered by an on-board battery and are fully wireless. They use Bluetooth both to stream music and other audio to the glasses and to control the device, as with commercial audio glasses.

Noise cancellation runs in real time on the glasses. Unlike concurrent work~\cite{yuan2026}, our system does not require a wired connection to an external computer or processing board, and nothing is placed in or over the ear. This allows the glasses to be used in everyday environments such as offices, caf\'es and public transit, rather than only in a lab.

Qualitatively, all participants in our live experiments described the ANC-on condition as a subtle ``suction'' sensation, similar to what is experienced with ANC headphones. This sensation arises when low-frequency noise is strongly reduced, and is notable here since there is no seal around the ear. However, this perceptual cue does not by itself show that listening becomes easier. To quantify the benefits, we perform objective measurements and a listening study, which we describe next.

\section{Learning-Based Noise Cancellation}\label{sec:ml}
\textbf{On-device deep learning.} Our system uses an on-device deep learning algorithm to cancel noise at the wearer's ears. The algorithm runs in real time on the smart glasses: it listens through the microphones on the frame and drives the open-ear speakers to cancel the noise that reaches each ear. All computation is performed on the glasses, and no processing is offloaded to a phone, a computer or the cloud. The deep learning model has only 12\,k parameters, which makes it small enough to run on a wearable processor alongside audio streaming, and it continuously adapts as the sound around the wearer changes. The model was trained without any recordings from the participants or the rooms used in our evaluation.

\textbf{One-time calibration.} Before first use, each wearer performs a short calibration, similar to setting up Face ID on a phone. During calibration, the glasses play a few test sounds, each about 10\,s long, which are recorded with a temporary microphone placed at the ear while the wearer wears the glasses at a few positions on the nose. This captures how sound from the glasses reaches that wearer's ears. After calibration, the microphone is removed and is not needed during use.

Calibration is a one-time process that does not need to be repeated. We find that the calibration depends on the wearer and not on the room: a wearer calibrates once, in any room, and the same calibration is reused wherever the glasses go. Calibration can also be performed in an ordinary room with background noise. During wear, as the glasses slide down the nose and are pushed back up, the system automatically selects the stored calibration that matches how the glasses currently sit.

\section{Evaluation Setup}
\begin{figure}[t]
\centering
\includegraphics[width=\columnwidth]{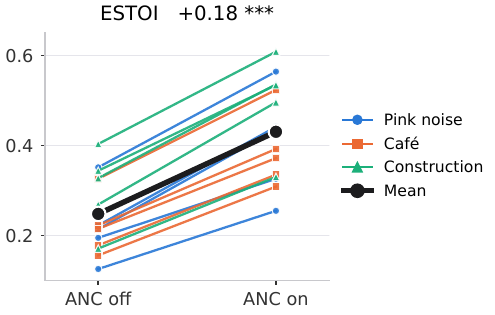}
\caption{\textbf{Speech intelligibility.} ESTOI of speech played by the glasses, measured at the ear with ANC off and on. ESTOI ranges from 0 to 1, and higher is better. Each line is one run, for five participants and three noise types; black is the mean. $^{***}p<0.001$, Wilcoxon signed-rank test.}
\label{fig:estoi}
\end{figure}

\begin{figure}[t]
\centering
\includegraphics[width=\columnwidth]{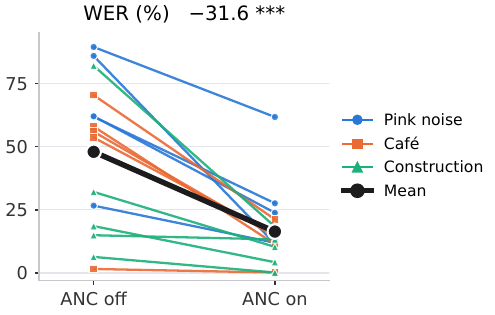}
\caption{\textbf{Speech recognition.} Word error rate (WER) of a speech recognizer on speech played by the glasses, measured at the ear with ANC off and on. Lower is better. Each line is one run; black is the mean. $^{***}p<0.001$, Wilcoxon signed-rank test.}
\label{fig:wer}
\end{figure}

\textbf{Live experiments.} We recruited five participants. Each participant wore our glasses in a different office or conference room that was not used during the development of our system. A loudspeaker placed 2--3\,m to the left of the participant played three types of noise: pink noise, caf\'e babble and construction noise. Each noise was played for 60\,s at 65--67\,dB(C) at the listener, and each participant heard different noise recordings.

While the noise played, the glasses streamed speech (audiobook readings) or music to their own speakers. We played each clip first with ANC off and then with ANC on, which gives 15 runs in total (five participants $\times$ three noise types). To record what the wearer hears, we placed a microphone at the entrance of the ear canal. Apart from the one-time calibration (\S\ref{sec:ml}), this microphone is used only for evaluation and is not needed during use.

\begin{figure}[t]
\centering
\includegraphics[width=\columnwidth]{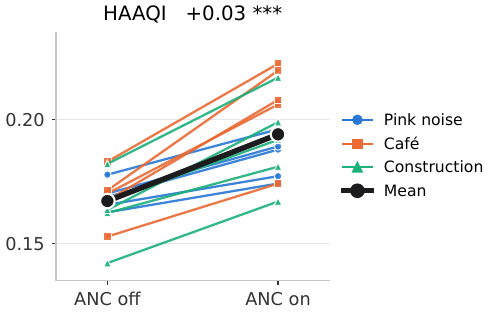}
\caption{\textbf{Music quality.} HAAQI of music played by the glasses, measured at the ear with ANC off and on. Higher is better. Each line is one run; black is the mean. $^{***}p<0.001$, Wilcoxon signed-rank test.}
\label{fig:haaqi}
\end{figure}

\begin{figure*}[!t]
\centering
\begin{minipage}[t]{0.42\textwidth}\centering
\includegraphics[height=2.45in]{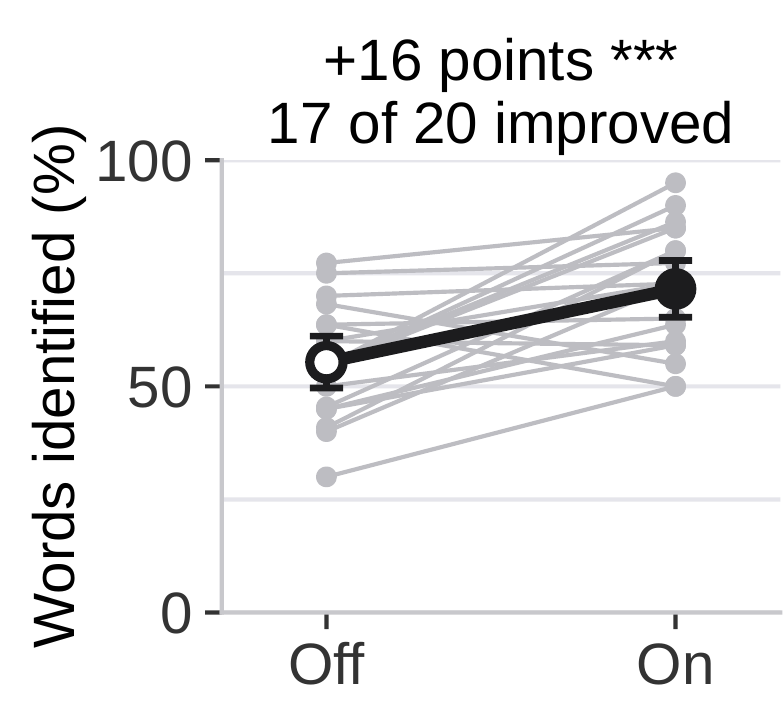}
\captionof{figure}{\textbf{Words identified.} Percentage of words identified by each of the 20 participants with ANC off and on. Gray lines show individual participants; black shows the mean with 95\% confidence intervals. $^{***}p<0.001$, Wilcoxon signed-rank test.}
\label{fig:words}
\end{minipage}\hfill
\begin{minipage}[t]{0.42\textwidth}\centering
\includegraphics[height=2.45in]{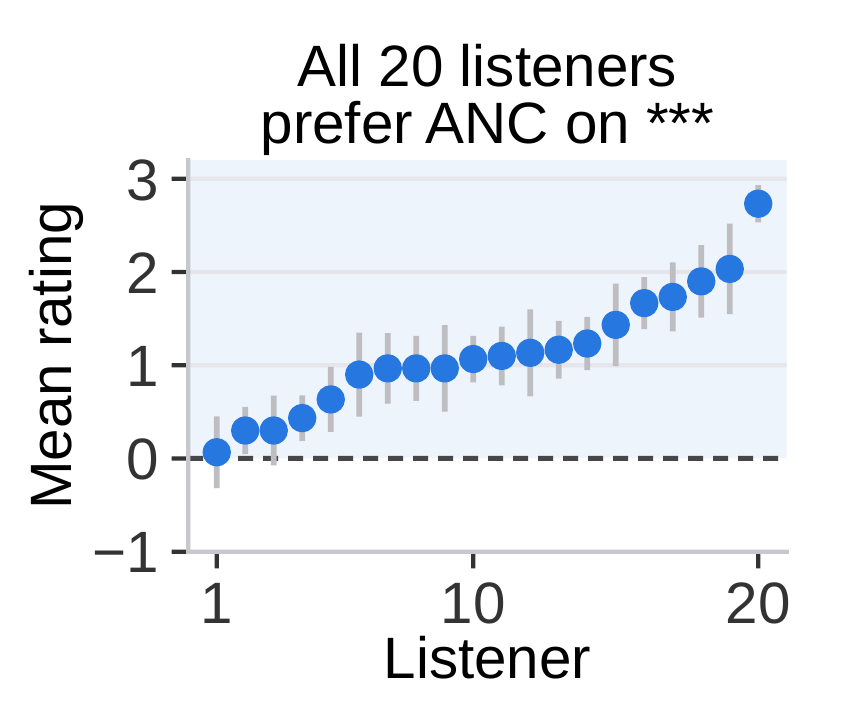}
\captionof{figure}{\textbf{Preference.} Mean rating of ANC on relative to ANC off for each participant, from $-3$ (much worse) to $+3$ (much better), sorted by rating, with 95\% confidence intervals. $^{***}p<0.001$, Wilcoxon signed-rank test.}
\label{fig:pref}
\end{minipage}
\end{figure*}

\textbf{Metrics.} We use the following metrics on the in-ear recordings:
\begin{itemize}[leftmargin=*,itemsep=1pt,topsep=2pt]
\item \emph{ESTOI and STOI.} ESTOI~\cite{estoi} and STOI~\cite{stoi} predict the intelligibility of speech from a recording, on a scale from 0 to 1. Higher is better.
\item \emph{Word error rate (WER).} We transcribe the speech at the ear using Qwen3-ASR~\cite{qwen3asr} and compute the percentage of words that are transcribed incorrectly. Lower is better.
\item \emph{HAAQI.} The Hearing-Aid Audio Quality Index~\cite{haaqi} estimates the quality of music compared to a clean reference. Higher is better.
\end{itemize}
Since each run is recorded with ANC off and on, we test for statistical significance using the Wilcoxon signed-rank test on the paired runs.

\textbf{Listening study.} We recruited 20 participants on Prolific~\cite{prolific}. All participants were native English speakers, reported no hearing difficulties and passed a headphone screening test~\cite{woods}. Participants listened over headphones to the in-ear recordings from our live experiments, and therefore heard what the wearers heard.

The study had two parts. In the first part, participants heard 42 speech excerpts, each 4--6\,s long, with ANC either off or on. For each excerpt, they selected a missing word from four similar-sounding options, similar to the modified rhyme test~\cite{mrt}. In the second part, participants heard the same 6\,s of speech or music with ANC on and ANC off, in random order, and rated ANC on relative to ANC off on the seven-point scale of ITU-T P.800 and P.808~\cite{p800,p808}, from much worse ($-3$) to much better ($+3$). We kept the level reduction produced by ANC in these recordings. We included attention checks, and none of the participants were excluded.

\section{Results}
Table~\ref{tab:summary} summarizes our results. With ANC on, all objective metrics and both parts of the listening study improve. We describe each result below.

\begin{table}[t]
\centering\small
\caption{Summary of results with ANC off and on.}
\label{tab:summary}
\renewcommand{\arraystretch}{1.15}
\begin{tabular}{@{}lccc@{}}
\hline
\textbf{Metric} & \textbf{Off} & \textbf{On} & \textbf{Improved}\\
\hline
\multicolumn{4}{@{}l}{\emph{Speech played by the glasses (15 runs)}}\\
ESTOI $\uparrow$ & 0.25 & 0.43 & 15 of 15\\
STOI $\uparrow$ & 0.58 & 0.72 & 15 of 15\\
WER $\downarrow$ & 47.8\% & 16.2\% & --\\
\multicolumn{4}{@{}l}{\emph{Music played by the glasses (15 runs)}}\\
HAAQI $\uparrow$ & -- & +0.03 & 15 of 15\\
\multicolumn{4}{@{}l}{\emph{Listening study (20 participants)}}\\
Words identified $\uparrow$ & 55\% & 72\% & 17 of 20\\
Prefer ANC on & -- & -- & 20 of 20\\
\hline
\end{tabular}
\end{table}

\subsection{Speech intelligibility}
Fig.~\ref{fig:estoi} shows ESTOI for speech played by the glasses with ANC off and on. ANC increases ESTOI from 0.25 to 0.43 on average. The improvement holds in all 15 runs, across all participants and all three noise types ($p<0.001$). STOI shows the same trend and increases from 0.58 to 0.72, again in all 15 runs. These results show that our system improves the intelligibility of the audio played by the glasses in the presence of pink noise, caf\'e babble and construction noise.

\subsection{Speech recognition}
Next, we evaluate whether ANC improves the accuracy of automatic speech recognition on the audio that reaches the ear. Fig.~\ref{fig:wer} shows that with ANC off, the speech recognizer has a word error rate of 47.8\%. With ANC on, the word error rate drops to 16.2\%, a 3$\times$ reduction in errors. We also verified that ANC does not change the speech played by the glasses; the improvement comes from reducing the noise at the ear.

\subsection{Music quality}
Fig.~\ref{fig:haaqi} shows HAAQI for music played by the glasses. With ANC on, HAAQI improves in all 15 runs, across all participants and noise types ($p<0.001$). This shows that the benefits of our system extend from speech to music playback.

\subsection{Listening study}
\textbf{Word identification.} Fig.~\ref{fig:words} shows the percentage of words identified by each participant. With ANC on, participants identified 72\% of words, compared to 55\% with ANC off, and 17 of the 20 participants improved. The gain is largest for sentences where the noise masks the speech the most: for the most masked third of the sentences, participants identified 24 percentage points more words with ANC on. The gain is smallest for construction noise, whose gaps already let listeners hear parts of the speech.

To understand this gain, we computed a simplified Speech Intelligibility Index (SII)~\cite{sii} for each target word. Words with a higher SII were identified more often ($\rho=0.46$). ANC increased the SII of the target word by 0.15 on average, which alone accounts for more than half of the gain in word identification. This suggests that ANC helps by uncovering speech that the noise would otherwise bury.

\textbf{Preference.} Fig.~\ref{fig:pref} shows the mean rating of ANC on relative to ANC off for each participant. All 20 participants rated ANC on higher than ANC off on average ($p<0.001$).

\section{Applications and Future Work}
Today, the audio on smart glasses is most useful in quiet settings. Noise cancellation on open-ear smart glasses can extend it to noisy settings and enable a number of applications:
\begin{itemize}[leftmargin=*,itemsep=1pt,topsep=2pt]
\item \emph{Calls and voice assistants.} Wearers can follow a call or a voice assistant in offices, caf\'es and public transit without switching to earbuds.
\item \emph{Music and podcasts.} Wearers can listen to music and podcasts in noisy environments while keeping their ears open.
\item \emph{Navigation and notifications.} Spoken directions and alerts can remain audible on busy streets and in transit.
\item \emph{All-day wear.} Since nothing is placed in or over the ear, the glasses can be worn throughout the day while the wearer stays aware of their surroundings.
\end{itemize}
\textbf{Generalization.} Our live experiments were conducted in rooms that were not used during the development of our system, and each participant heard different noise recordings. The listening study used recordings from the wearers' ears, rather than simulated audio. Together, these results suggest that the benefits of ANC on smart glasses carry over to new rooms and new wearers.

\textbf{Future work.} Looking ahead, we envision eyewear that shapes what wearers hear, just as lenses shape what they see. Our system can serve as a building block for richer capabilities, such as spatially selective cancellation that suppresses traffic noise while preserving the voice of a conversation partner.

\section{Conclusion}
We present the first wireless active noise cancellation system for open-ear smart glasses. Our live evaluation on five people in five different rooms shows that ANC improves the intelligibility of speech, the accuracy of speech recognition and the quality of music played by the glasses, and all 20 participants in our listening study preferred ANC on. Our work shows that there is a path towards noise cancellation that can ship in commercial smart glasses. More broadly, our results show that open-ear smart glasses do not have to give up clear audio in noisy environments in order to keep the ears open.

\end{document}